\pdfoutput=1
\documentclass[journal,comsoc]{IEEEtran}
\usepackage[utf8]{inputenc}
\usepackage[T1]{fontenc}
\usepackage{amsmath,amssymb}
\usepackage{amsthm}
\newtheorem{theorem}{Theorem}
\newtheorem{proposition}{Proposition}
\usepackage{booktabs}
\usepackage{tabularx}
\usepackage{hyperref}
\makeatletter
\def\caption@documentclass{standard}
\makeatother
\usepackage[font=small,labelfont=bf,labelsep=colon]{caption}
\usepackage{balance}
\usepackage{cite}
\usepackage{needspace}
\usepackage{etoolbox}
\usepackage{tikz}
\usetikzlibrary{shapes.geometric, arrows.meta, positioning, fit, calc, backgrounds}
\usepackage{url}
\usepackage{bookmark}
\usepackage{xcolor}
\definecolor{IEEEsection}{RGB}{0,112,192}

\newcommand{\tablefoot}[1]{\par\vspace{10pt}\footnotesize\noindent #1\par}
\preto{\section}{\Needspace{10\baselineskip}}
\renewcommand{\arraystretch}{1.0}
\title{Congestion-Aware and Trust-Guarded Forwarding for Smartphone Mesh Networks: Design and Field Evaluation}

\author{Hassaan~Anwar,~\IEEEmembership{Student Member,~IEEE},
        Usman~Abbasi$^*$,~\IEEEmembership{Member,~IEEE},
        Sajid~Iqbal,~\IEEEmembership{Member,~IEEE},
        Muhammad~Adnan,~\IEEEmembership{Member,~IEEE},
        and~Ijaz~Ahmed%
\thanks{H.~Anwar and U.~Abbasi are with the Department of Electrical Engineering, National University of Computer and Emerging Sciences (FAST-NUCES), Peshawar Campus, Peshawar 25000, Pakistan (e-mail: hassaananwar12345@gmail.com; usman.abbasi@nu.edu.pk).}%
\thanks{S.~Iqbal is with the Department of Electrical Engineering, National University of Computer and Emerging Sciences (FAST-NUCES), Chiniot-Faisalabad Campus, Chiniot 35400, Pakistan (e-mail: sajid.iqbal@nu.edu.pk).}%
\thanks{M.~Adnan is with the Department of Electrical Engineering, National University of Computer and Emerging Sciences (FAST-NUCES), Islamabad Campus, A.K. Brohi Road, H-11/4, Islamabad 44000, Pakistan (e-mail: m.adnan@nu.edu.pk).}%
\thanks{I.~Ahmed is with the School of Engineering, University of Tasmania, Hobart, Australia (e-mail: ijaz.ahmed@utas.edu.au).}%
\thanks{$^*$Corresponding author: Usman Abbasi (e-mail: usman.abbasi@nu.edu.pk).}%
}

\begin{document}
\maketitle

\begin{abstract}
Smartphone mesh networks lack a forwarding mechanism that prevents a single misbehaving peer from injecting beyond its budget under burst traffic without cellular infrastructure. This paper presents a six-guard forwarding stack for commodity Android phones that combines deduplication, per-peer tiered rate limiting, trust scoring, exponential-backoff blacklisting, zombie liveness detection, and store-and-forward fallback into a single inbound decision path. The contribution is fourfold: (i) a guard-chain architecture that applies six mechanisms in a fixed order, where each mechanism targets one failure mode measured in the field; (ii) a guard-chain work-optimality theorem proving that ordering guards by cost and rejection probability minimises expected per-packet work; (iii) an amplification bound showing that under a forwarding budget $B$ and cluster size $c$, the ratio of forwarded to injected packets is at most $cB/r_\text{inj}$; and (iv) a field evaluation on 16 commodity Android phones over 12 days that attributes each of 102 emergency drops, 432 rate-limit activations, 218 HMAC rejections, and 14 zombie detections to the guard designed to handle it. Compared with existing work, which typically optimises BLE periodic advertising through simulation on single-vendor hardware, this paper advances the state of the art in three respects: it provides analytical guarantees---a work-optimality theorem and an amplification bound---that existing work lacks; it addresses per-peer trust, rate enforcement, and liveness, which existing work does not consider; and it validates the full guard stack on a heterogeneous fleet of 16 commodity phones under burst, multi-hop, and partition-recovery conditions, capturing the radio contention and OS-level policies that simulation cannot reproduce. The deployment data, the analytical results, and the source code are available to support reproducibility.
\end{abstract}


\section{Introduction}\label{sec:intro}

Smartphone mesh networks can be assembled from commodity phones carrying Bluetooth Low Energy (BLE) and Wi-Fi Peer-to-Peer radios, which makes them attractive for disaster response, rural communication, and campus-scale collaboration where cellular coverage is absent or has failed~\cite{btmeshspec,baert2018}. The default forwarding strategy is managed flooding, in which every node relays every unseen packet. Flooding requires no routing state and is simple and robust to topology change, but it degrades sharply under burst traffic because the broadcast multiplies the forwarding load by the number of neighbours at each hop~\cite{lin2023}. Prior work characterises flooding behaviour and its saturation limits, proposes improved flooding schemes, and develops misbehaviour-detection mechanisms, but none evaluates a per-peer guard stack on real multi-vendor Android hardware under burst, multi-hop, and partition-recovery conditions~\cite{baert2018,lin2023,hosseinkhani2025}. Simulation-only evaluations cannot capture the radio contention, thermal throttling, and OS background policies that dominate field behaviour on commodity phones.

\paragraph{Key contribution.}
This paper addresses the gap with a six-guard forwarding stack for commodity Android phones. The contribution is fourfold:
\begin{enumerate}
\item \textbf{Guard-chain architecture:} six mechanisms --- deduplication, per-peer tiered rate limiting, trust scoring, exponential-backoff blacklisting, zombie liveness detection, and store-and-forward fallback --- are applied in a fixed inbound order, where each mechanism targets one failure mode measured in the field deployment.
\item \textbf{Work-optimality theorem:} ordering the guards by increasing cost and decreasing rejection probability minimises expected per-packet work, so the cheapest gate runs first and the most expensive gate runs last.
\item \textbf{Amplification bound:} under a forwarding budget $B$ and cluster size $c$, the ratio of forwarded to injected packets is at most $cB/r_\text{inj}$, which provides a design-time upper bound on rebroadcast amplification.
\item \textbf{Field evaluation:} a 12-day deployment of 16 commodity Android phones attributes each of 102 emergency drops, 432 rate-limit activations, 218 HMAC rejections, and 14 zombie detections to the guard designed to handle it, with the deployment data, the analytical results, and the source code available to support reproducibility.
\end{enumerate}

The guard stack is implemented in the Samizdat mesh application on the Android platform. Samizdat is a Kotlin mesh application that exports a telemetry snapshot at regular intervals and uses the Google Nearby Connections service over BLE and Wi-Fi Peer-to-Peer for transport. The testbed fleet mixes OEMs, including Samsung, Google, Xiaomi, realme, Infinix, and vivo devices, which mirrors the hardware heterogeneity that simulation cannot capture. The deployment ran from 27 February to 10 March 2026 and collected 1,812 telemetry snapshots, which recorded 71,326 packets sent and 16,133 packets dropped. The data describes a sustained burst window, with 96.9\% of the packets sent falling on 09--10 March, bracketed by idle days in which the network recorded little traffic. A triage of the 7,339 logged incidents isolated 677 genuine-field events, of which the catalogue reports four categories of failure mode, each mapped onto the guard that addresses it.

Section~\ref{sec:related} positions the work against the Bluetooth Mesh flooding standard and its known failure modes. Section~\ref{sec:design} describes the forwarding framework as implemented. Section~\ref{sec:methodology} defines the field methodology. Section~\ref{sec:results} reports the field evidence and maps it onto the design. Section~\ref{sec:limitations} states the limitations of the design and records the provenance of the field data, and Section~\ref{sec:conclusion} closes with the lessons learnt.

\section{Background and Related Work}\label{sec:related}

\paragraph{Literature positioning.}
This section reviews the literature that documents the saturation problem of Section~\ref{sec:intro}, and it closes with the gap that the design of Section~\ref{sec:design} fills.

\subsection{Managed Flooding in Bluetooth Mesh}\label{sec:rel-bm}
The Bluetooth Mesh Profile, published in 2017, standardises a flooding-based approach to multi-hop delivery over BLE advertising \cite{btmeshspec}. Every relay node maintains a message cache of recently seen packets and forwards each unseen packet to all of its neighbours. The TTL field bounds the reach of a packet, and the cache prevents a packet from circulating indefinitely. Baert et al.\ provide the first detailed experimental evaluation of the standard, measuring delivery performance, latency, and the cost of the friendship mechanism on real hardware \cite{baert2018}. Their study establishes the baseline behaviour of managed flooding: it works well under light load and degrades as traffic grows.

\subsection{Broadcast Storms and Saturation}\label{sec:rel-storm}
The known failure mode of flooding is the broadcast storm. Lin and Su study a Bluetooth mesh under broadcast-storm conditions and propose a mechanism that improves delivery by adapting the relay decision to local congestion, reporting measurable gains in delivery ratio and latency \cite{lin2023}. Their work confirms that the saturation regime is a real property of the standard, not an artefact of a particular implementation, and that mitigation must act at the relay decision itself. Baghel and Shan address the same saturation problem in BLE periodic advertising for dense IoT networks and propose improved flooding schemes that reduce redundant relays, but their evaluation is simulation-only and does not implement per-peer guards \cite{baghel2025}. The storm is not specific to Bluetooth Mesh: Vegni and Natalizio analyse the broadcast-storm problem in vehicular ad hoc networks and propose a forwarder-selection scheme that limits redundant rebroadcasts \cite{vegni2015}. Lochert, Scheuermann and Mauve survey congestion-control mechanisms for mobile ad hoc networks \cite{lochert2007}.

\subsection{Mobile Bluetooth Mesh Feasibility}\label{sec:rel-mobile}
HosseinKhani, Gomez and Nabi introduce mobile Bluetooth mesh networks (MBMN), a concept in which nodes move with users while forming a mesh, and evaluate it on nRF52840 dongles under static and mobile conditions \cite{hosseinkhani2025}. They report delivery ratios above 90\% under light traffic and identify the saturation of relay nodes under flooding-based transmission as a limitation of the approach. In contrast, their setup, purpose-built radio dongles carrying light traffic, is not directly comparable with a fleet of commodity phones carrying burst traffic, a distinction we return to in Section~\ref{sec:res-discussion}. Three further lines of evidence bound the feasibility question from the hardware side. Sirur et al.\ demonstrate a BLE mesh for mobile devices \cite{sirur2015}. Liu et al.\ build a mobile ad hoc network over Wi-Fi Direct with off-the-shelf Android phones, avoiding the operating-system and driver modifications that earlier attempts required \cite{liu2016}. HosseinKhani and Nabi contribute BMSim, an event-driven Bluetooth Mesh simulator validated against an eleven-dongle deployment \cite{hosseinkhani2024}.

\subsection{Machine-Learning-Augmented Routing}\label{sec:rel-ml}
A separate line of work replaces or augments flooding with learned next-hop decisions. Islam and Hasan combine multi-model machine learning with an AODV fallback for Bluetooth mesh routing \cite{islam2025}. Their evaluation is simulation-only and assumes stationary nodes, so the approach remains orthogonal to our concern: it addresses route quality, whereas our guards address the congestion and misbehaviour that flooding itself generates under load.

\subsection{Trust and Misbehaviour}\label{sec:rel-trust}
A separate line of work guards forwarding against nodes that misbehave. Marti et al.\ introduced the watchdog and pathrater mechanisms, which monitor whether neighbours forward transit traffic and score routes accordingly \cite{marti2000}. The 2ACK scheme extends the same idea by demanding acknowledgement of each forwarded packet \cite{manvi2010}. Trust-based routing formalises the scoring step that both mechanisms rely on \cite{pushpa2009,zhang2010}. In intermittently connected networks, where misbehaviour cannot be observed continuously, Li and Das select next hops by reputation accumulated over encounters \cite{li2013}. Tseng, Chou and Chao survey black-hole attacks, in which a node accepts traffic and then discards it \cite{tseng2011}. These schemes detect misbehaviour at the routing or forwarding layer, whereas the stack of Section~\ref{sec:design} applies per-peer enforcement, rate limiting, blacklisting, and liveness detection at the transport layer of a deployed smartphone mesh.

\subsection{The Gap}\label{sec:rel-gap}
The surveyed work characterises the failure modes of flooding and offers remedies that act on the broadcast policy, on route selection or on misbehaviour detection, each in isolation. None of the surveyed literature evaluates per-peer rate limiting, trust scoring, blacklisting, and liveness detection as a coordinated stack on real multi-vendor Android devices, under burst, multi-hop, and partition-recovery conditions. Our companion review documents the stack of the Samizdat application \cite{anwar2026}, and Section~\ref{sec:design} presents it as implemented. Sections~\ref{sec:methodology} and~\ref{sec:results} evaluate it against the field evidence.

\section{Design}\label{sec:design}

\paragraph{Design rationale.}
To fill the gap of Section~\ref{sec:rel-gap}, this section describes the forwarding framework as implemented, states the guard constants of Table~\ref{tab:guards}, and closes with why the whole stack, rather than any single guard, is the contribution.

The framework is implemented in Samizdat, a mesh messaging application for Android that uses the Google Nearby Connections service over BLE and Wi-Fi Peer-to-Peer. All guard logic lives in the transport and security packages of the application; this section describes exactly what the code does. Table~\ref{tab:guards} lists the guard constants and their source locations.

\begin{table*}[!t]
\centering
\small
\caption{Guard constants of the forwarding framework}
\label{tab:guards}
\begin{tabularx}{\linewidth}{l X l}
\toprule
\textbf{Guard} & \textbf{Parameter} & \textbf{Value} \\
\midrule
Message cache & capacity / entry TTL / eviction & 2000 / 10 min / oldest-25\% threshold scan \\
Rate limiter & PROTOCOL / EMERGENCY / CONTROL / DATA / BULK (pkts/s/peer) & 10 / 5 / 50 / 200 / 500 \\
Rate limiter & forwarding budget (pkts/s/peer) & 100 \\
Blacklist & auto-ban threshold / base ban / doubling / max ban / manual & 50 violations / 1 h / $\times$2 per repeat offence / 24 h / permanent \\
Trust scorer & valid $+1$, ACK $+2$, rate-limit $-10$, HMAC $-5$, forward-budget $-3$, blacklist $-50$; untrusted below $-20$; clamp $\pm 500$ & session-scoped, no decay \\
Heartbeat & zombie threshold & $\max(\text{interval} \times 6, 45\,000)$ ms; transfer-exempt \\
TTL & default / emergency & 5 / 15 \\
\bottomrule
\end{tabularx}
\tablefoot{Values verified against the application source on 2026-08-16. The trust scorer's session-scoped scores reset on restart; no decay is implemented.}
\end{table*}

\subsection{Inbound Decision Path}\label{sec:design-inbound}
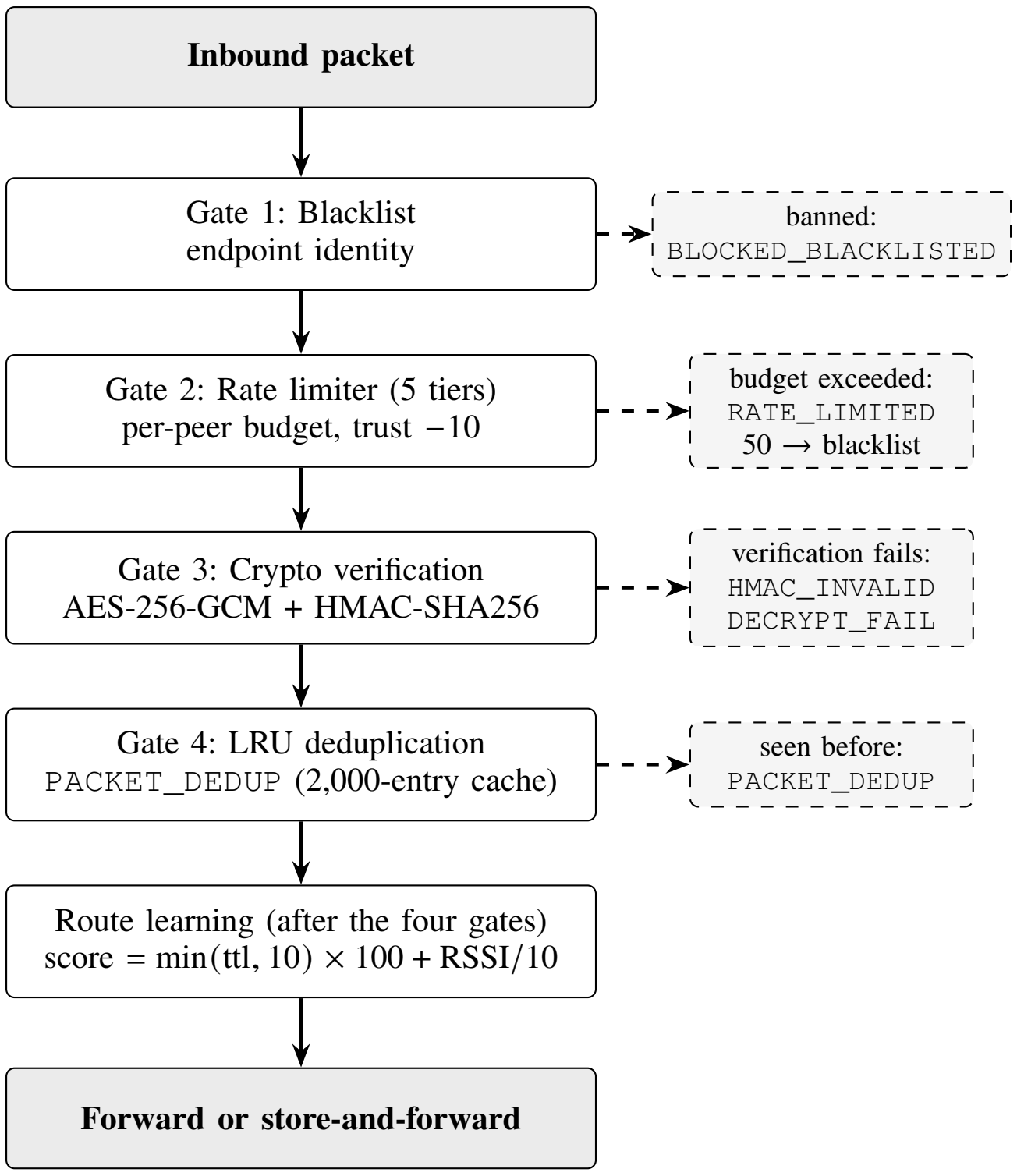
\begin{figure}[!t]
\centering
\begin{tikzpicture}[
font=\footnotesize,
gate/.style={draw, rounded corners=2pt, minimum width=5.0cm, minimum height=0.95cm, align=center},
endnode/.style={draw, rounded corners=2pt, minimum width=5.0cm, minimum height=0.85cm, align=center, fill=black!8},
drop/.style={draw, dashed, rounded corners=2pt, minimum width=2.4cm, align=center, font=\scriptsize, fill=black!4},
arr/.style={-{Stealth[length=2mm]}, thick}
]
\node[endnode] (start) at (2.5cm,0cm) {\textbf{Inbound packet}};
\node[gate] (bl) at (2.5cm,-1.5cm) {Gate 1: Blacklist\\ endpoint identity};
\node[gate] (rate) at (2.5cm,-3.0cm) {Gate 2: Rate limiter (5 tiers)\\ per-peer budget, trust $-10$};
\node[gate] (crypto) at (2.5cm,-4.5cm) {Gate 3: Crypto verification\\ AES-256-GCM + HMAC-SHA256};
\node[gate] (dedup) at (2.5cm,-6.0cm) {Gate 4: LRU deduplication\\ \texttt{PACKET\_DEDUP} (2,000-entry cache)};
\node[gate] (route) at (2.5cm,-7.5cm) {Route learning (after the four gates)\\ score $=\min(\mathrm{ttl},10)\times 100+\mathrm{RSSI}/10$};
\node[endnode] (forward) at (2.5cm,-9.0cm) {\textbf{Forward or store-and-forward}};
\node[drop] (bldrop) at (7.0cm,-1.5cm) {banned:\\ \texttt{BLOCKED\_BLACKLISTED}};
\node[drop] (rdrop) at (7.0cm,-3.0cm) {budget exceeded:\\ \texttt{RATE\_LIMITED}\\ 50 $\to$ blacklist};
\node[drop] (cdrop) at (7.0cm,-4.5cm) {verification fails:\\ \texttt{HMAC\_INVALID}\\ \texttt{DECRYPT\_FAIL}};
\node[drop] (ddrop) at (7.0cm,-6.0cm) {seen before:\\ \texttt{PACKET\_DEDUP}};
\draw[arr] (start) -- (bl);
\draw[arr] (bl) -- (rate);
\draw[arr] (rate) -- (crypto);
\draw[arr] (crypto) -- (dedup);
\draw[arr] (dedup) -- (route);
\draw[arr] (route) -- (forward);
\draw[arr,dashed] (bl.east) -- (bldrop.west);
\draw[arr,dashed] (rate.east) -- (rdrop.west);
\draw[arr,dashed] (crypto.east) -- (cdrop.west);
\draw[arr,dashed] (dedup.east) -- (ddrop.west);
\end{tikzpicture}
\caption{Inbound decision path of the forwarding framework. The connection-level gates (blacklist, budget, and identity) run in order, followed by deduplication and route learning, while zombie liveness runs in the background. The drop events of the right column are logged for the incident catalogue.}
\label{fig:design-path}
\end{figure}

Every inbound packet passes through the same decision path, which applies the guards in a fixed order; Figure~\ref{fig:design-path} shows the path. Two steps on the path are supporting rather than part of the six per-peer guards of Section~\ref{sec:intro}: route learning, which maintains the routing table, and cryptographic verification, which authenticates the sender's identity.

The first two gates, the blacklist and the rate limiter, are keyed on the endpoint identity assigned by the connection service rather than on the self-declared source identifier, which any peer can spoof. A blacklisted peer's packets are dropped silently at the first hop, and fifty rate-limit violations within a session auto-blacklist the peer for one hour, with the ban duration doubling on each repeat offence up to 24~h and manual bans never expiring. Each packet is classified into one of five tiers --- protocol, emergency, control, data, and bulk transfer --- with the per-peer budgets of Table~\ref{tab:guards}; a peer that exceeds its budget is dropped and logged as \texttt{RATE\_LIMITED}, recording a trust penalty that counts toward the auto-ban threshold.

The third gate is the cryptographic one. Nodes exchange ECDH P-256 public keys inside point-to-point \texttt{IDENTITY} packets, which are never forwarded. Payloads for unicast data, store-and-forward, and acknowledgement packets are protected with AES-256-GCM and HMAC-SHA256 in an encrypt-then-MAC construction, following the pattern used by Signal and Matrix. Relays cannot decrypt or verify, and only the final destination strips the MAC and decrypts. Failures surface as \texttt{HMAC\_INVALID} and \texttt{DECRYPT\_FAIL} events.

The fourth gate is LRU deduplication. A thread-safe message cache of 2,000 entries marks each packet as seen on first arrival; a packet whose identifier is already present is dropped and logged as \texttt{PACKET\_DEDUP}. Entries age out after ten minutes, and when the cache exceeds its capacity the oldest 25\% of entries are evicted by a single threshold scan, so eviction stays linear in the cache size. Audio data is exempt from deduplication, since audio frames arrive at high frequency and carry their own sequence numbers; \texttt{IDENTITY} and \texttt{ROUTE\_ANNOUNCE} packets that are dropped by deduplication are not counted in the dropped-packet statistics. Unlike the fixed ten-minute cache of the Bluetooth Mesh Profile, this cache couples capacity with ageing, which bounds memory on long-running phones.

Route learning follows the four gates. For every inbound packet from a remote source, the node scores the route by $\min(\mathrm{ttl}, 10) \times 100$ plus $\mathrm{RSSI} / 10$ (integer division), where RSSI is the last-hop received signal strength in dBm. It accepts the new route when the score is better than the current one, or when the current next hop is no longer a neighbour. It also accepts the route when the current route is stale beyond 20~s and the new score is within 50 points of it. A node never learns a route to itself. The poison-reverse distance-vector update runs under a single lock across the routing table, the routing scores, and the route timestamps.

Zombie liveness detection runs alongside the path rather than on it, driven by periodic heartbeat exchanges. A neighbour that has been silent for $\max(\text{interval} \times 6, 45\,000)$ ms is disconnected and logged as a \texttt{ZOMBIE\_DETECTED} event. The 45~s floor prevents false positives from ordinary Bluetooth stalls under contested bandwidth, and endpoints with active transfers are exempt. Any inbound activity, including bytes and streams, refreshes the neighbour's last-seen timestamp.

\subsection{Outbound Decision Path}\label{sec:design-outbound}
When a node decides to forward a packet, it first checks whether the destination is a direct neighbour; otherwise it looks up the next hop in the routing table. The TTL is decremented before forwarding. A per-peer forwarding budget of 100 packets per second caps how many packets any single neighbour can cause the node to relay. This cap prevents amplification attacks, in which one peer injects packets addressed to non-existent destinations and the network floods on its behalf. Locally originated packets are exempt from the budget. Emergency packets are always flooded to every neighbour, subject to the same forwarding budget, so that the entire mesh sees the alarm while a single source cannot amplify an emergency flood. When no route exists, the node either queues the packet for store-and-forward delivery \cite{silva2015,soelistijanto2014} or, for data packets destined to an internet-connected peer, hands it to a cloud-relay fallback.

\subsection{Guard Parameters}\label{sec:design-params}
Table~\ref{tab:guards} summarises the guard constants. The rate-limiter budgets are deliberately generous relative to normal operation. The protocol tier allows 10~packets per second, while identity packets are sent once per connection and route announcements every 8--10~s. The emergency tier allows 5~packets per second, while the SOS beacon sends every 30~s. The tiers therefore shape pathological traffic without constraining legitimate use.

\subsection{Why the Whole Stack}\label{sec:design-why}
Each guard in the quotable catalogue targets one failure mode measured in the field catalogue of Section~\ref{sec:res-field}. The 102 emergency broadcasts that hit no route during a partition justify route learning, store-and-forward fallback, the emergency flooding rule, and the forwarding budget that bounds it. The 218 HMAC failures across four devices and the 432 rate-limit activations across twelve source devices feed the trust scorer and the blacklist, whose 50-violation threshold tolerates sporadic legitimate failures while isolating repeat offenders. The 14 zombie events follow silent partitions, which the liveness gate detects and repairs by disconnecting the dead neighbour. One guard remains unexercised in the catalogue: LRU deduplication, because no packet arrived twice at a node within the 10-minute cache window. The cloud-relay branch of the store-and-forward fallback stayed idle, because no non-emergency packet needed the internet path. One guard alone would leave the other failure modes open, which is why the stack, rather than any single mechanism, is the contribution.

\subsection{Summary and Lessons Learnt}\label{sec:design-summary}
The design lesson is that the guards key on the connection-service endpoint identity, not the claimed identity, and that every guard constant is traceable to a measured field failure. The inbound path applies the connection-level gates --- blacklist, budget, and identity verification --- before the message-handling steps of deduplication and route learning, so that only authenticated, in-budget packets from non-banned peers reach the routing table. Session-scoped trust is a deliberate simplification: scores reset on restart, which avoids stale judgements after OS updates or hardware swaps at the cost of losing long-term memory of abusers.

\section{Methodology}\label{sec:methodology}

\paragraph{Method.}
To test the framework of Section~\ref{sec:design}, this section describes the deployment and its telemetry exports, the derivation of the field figures, and the lessons learnt from the method itself.

\subsection{Deployment and Telemetry}\label{sec:meth-deployment}
We operated a testbed of 16 commodity Android phones for 12 days between 27 February and 10 March 2026. The fleet mixes OEMs, including Samsung, Google, Xiaomi, realme, Infinix, and vivo devices, which mirrors the hardware heterogeneity that simulation cannot capture. All communication ran through the Google Nearby Connections service over BLE and Wi-Fi Peer-to-Peer, and the application exported a telemetry snapshot at regular intervals; 1,812 snapshots were collected. Each snapshot records the running counters: packets sent, received, forwarded, and dropped, bytes sent and received, store-and-forward entries queued and delivered, and connection establishments and losses. The counters are cumulative values since process start rather than per-interval values, so the totals quoted in this paper are reconstructed by summing each device's final counter value per application session. Figure~\ref{fig:deployment-timeline} shows the daily distribution of the traffic over the window.

\begin{figure}[!t]
\centering
\begin{tikzpicture}[font=\footnotesize,x=0.66cm]
\draw[->] (0,-0.1) -- (0,2.4);
\foreach \v/\l in {0/$10^3$,1/$10^4$,2/$10^5$} {
  \draw (-0.08,\v) -- (0.08,\v);
  \node[left] at (-0.12,\v) {\l};
}
\node[rotate=90,anchor=south] at (-0.95,1.1) {packets sent};
\fill[black!30] (0.28,0) rectangle (0.72,0.339);
\node[above] at (0.5,0.339) {2,183};
\fill[black!30] (9.78,0) rectangle (10.22,1.775);
\node[above] at (10,1.775) {59,562};
\fill[black!30] (10.78,0) rectangle (11.22,0.981);
\node[above] at (11,0.981) {9,581};
\draw[dashed] (1.75,-0.12) -- (8.25,-0.12);
\node[above] at (5,-0.18) {no traffic};
\node[below,rotate=90,anchor=east] at (0.5,-0.45) {Feb 27};
\node[below,rotate=90,anchor=east] at (1.5,-0.45) {Feb 28 $\times$};
\node[below] at (5,-0.5) {Mar 1--7};
\node[below,rotate=90,anchor=east] at (9.5,-0.45) {Mar 8 $\times$};
\node[below,rotate=90,anchor=east] at (10,-0.45) {Mar 9};
\node[below,rotate=90,anchor=east] at (11,-0.45) {Mar 10};
\end{tikzpicture}
\caption{Deployment timeline. Bars are packets sent per day on a logarithmic scale; 96.9\% of the packets sent fell on 09--10 March. No traffic was recorded on 01--07 March, and no telemetry was recorded on 28 February and 08 March. The $t$ axis is in UTC days from 27 February.}
\label{fig:deployment-timeline}
\end{figure}
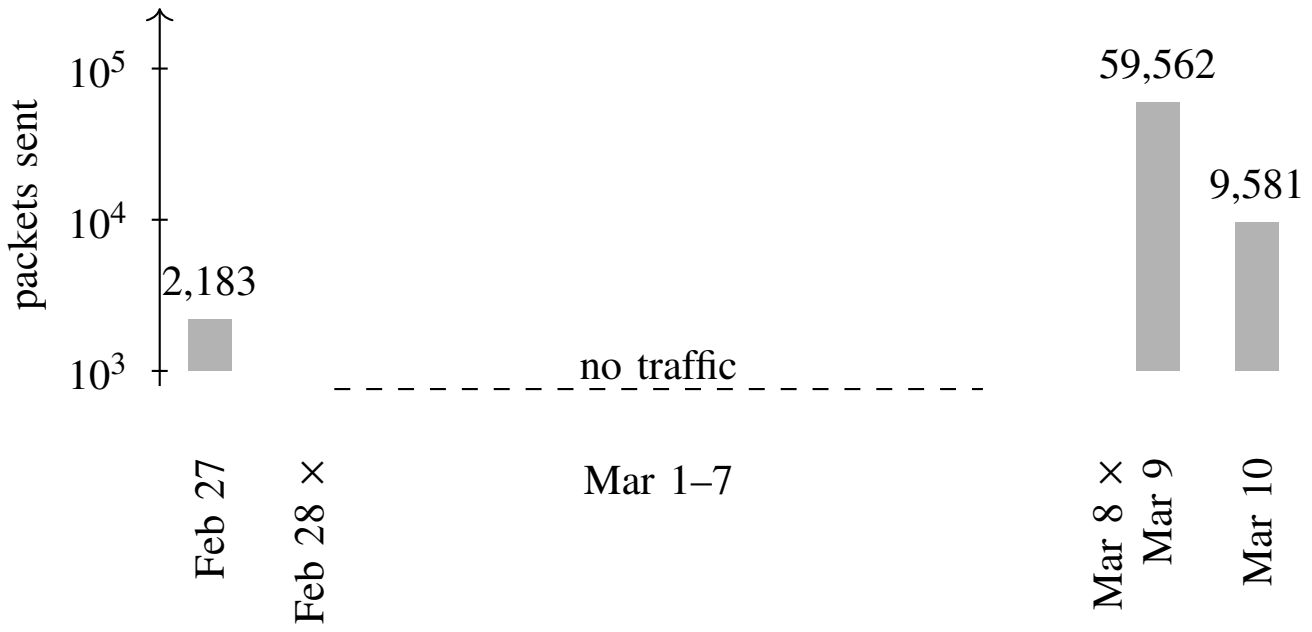
\begin{figure}[!t]
\centering
\input{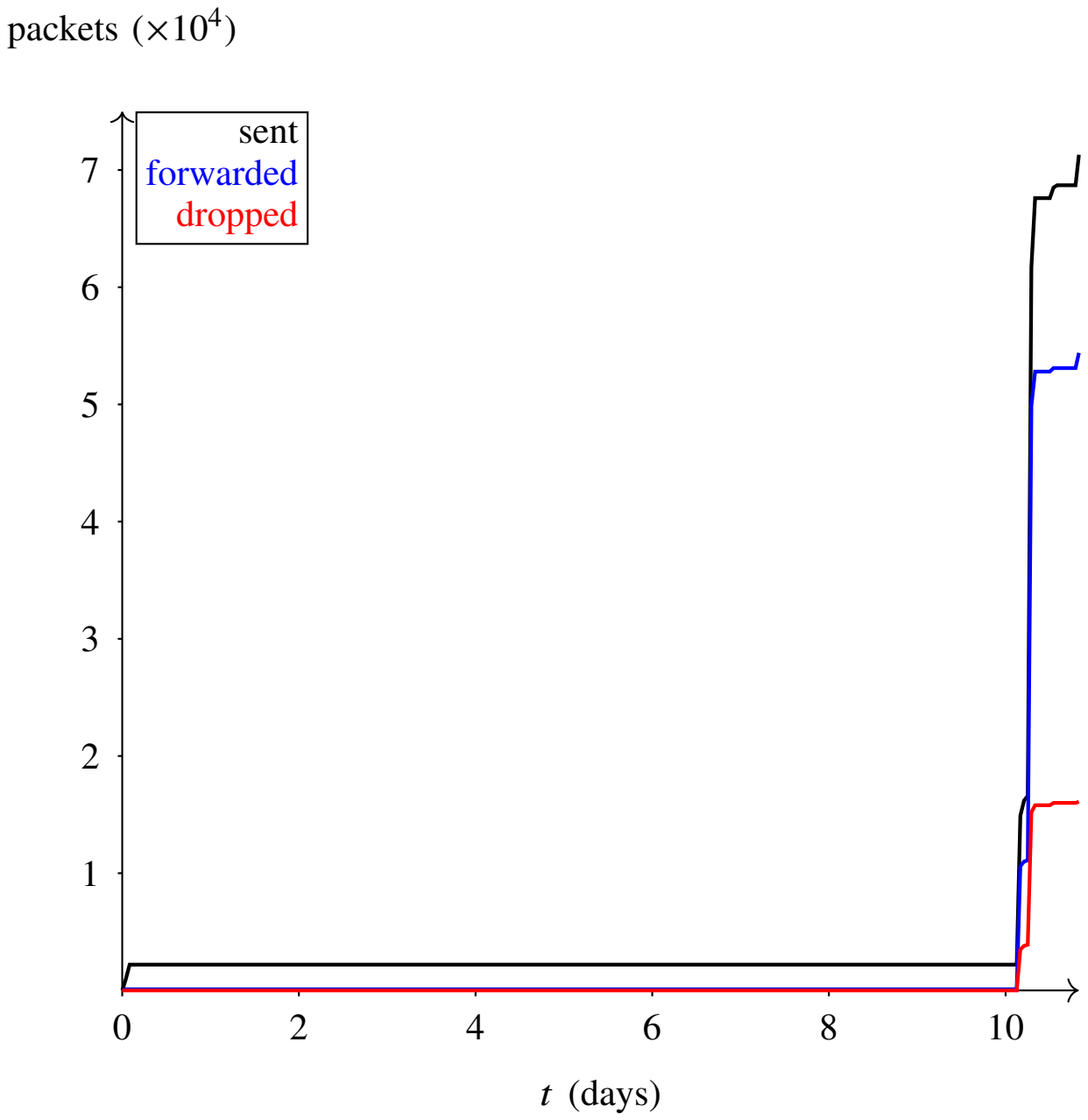}
\caption{Cumulative packets sent, forwarded and dropped over the deployment window. Curves are the cumulative totals reconstructed from the telemetry counters of the 1,812 snapshots; the endpoints approximate the totals of Section~\ref{sec:res-field}. The $t$ axis is in days from 27 February 16:59 UTC.}
\label{fig:field-curves}
\end{figure}
\subsection{Field Figures}\label{sec:meth-field}
The field figures of Section~\ref{sec:res-field} are derived from the exports. Figure~\ref{fig:field-curves} plots the cumulative totals reconstructed from the telemetry counters, so that the endpoints of the curves approximate the deployment totals. Figure~\ref{fig:ttl-timeline} plots the TTL-expiry events of the error log cumulatively by source device, and Figure~\ref{fig:storm} plots the emergency-broadcast drops over the same window. No new field collection was performed for this paper; the exports are those of the 12-day deployment. The triage that re-buckets the 7,339 raw incident entries into the catalogue of Section~\ref{sec:res-field} is documented in Section~\ref{sec:lim-provenance}.

\subsection{Summary and Lessons Learnt}\label{sec:meth-summary}
The lesson of the methodology is that an uncontrolled deployment cannot separate the effect of any single mechanism from the effect of the environment. The field evidence is therefore presented as a failure catalogue and a design rationale. The second lesson is that exported counters are cumulative values, reset when the application restarts, and logged incidents arrive in per-batch blobs. Every number quoted in this paper is therefore a sum or a re-bucket of the exports, which is why the provenance section records each transformation.

\section{Results}\label{sec:results}

\paragraph{Results.}
With the field evidence of Section~\ref{sec:methodology} in hand, this section reports the telemetry totals, the incident catalogue, and the mapping of each failure mode onto the guards of Section~\ref{sec:design}.

\subsection{Field Evidence}\label{sec:res-field}
Figure~\ref{fig:field-curves} plots the cumulative packets sent, forwarded, and dropped recorded by the 1,812 telemetry snapshots of the 12-day deployment. The forwarded curve follows the sent curve through the active hours, holding at roughly three-quarters of its value, so the relay load scales in lockstep with the injection volume, inflated by relay re-transmission. The dropped curve grows with the traffic volume, reaching 16,133 packets, a drop ratio of 22.6\% of the packets sent. Over the same window the deployment sent 15,125,627 bytes and received 4,015,615, recording 123 connection establishments against 146 losses. The activity is concentrated in time: 1,710 of the 1,812 snapshots record no connected peers, and 96.9\% of the packets sent fall on 09--10 March. The curves therefore describe a sustained burst window bracketed by idle days. The store-and-forward fallback was exercised exclusively during the partition: 34 entries were queued between 20:42 on 09 March and 12:54 on 10 March, UTC, against 60 deliveries. The delivery path therefore carried meaningful load exactly when the direct route was absent.

Transport-layer round-trip latency is meaningful only while a peer is connected. Of the 1,809 valid samples, 1,229 record no round-trip value. The 580 samples that record a round-trip value, all from the 09--10 March window, have a median of 11.6~s, a 90th percentile of 33.8~s, and a maximum of 45.9~s. These figures bound the latency of the relay path during the partition.

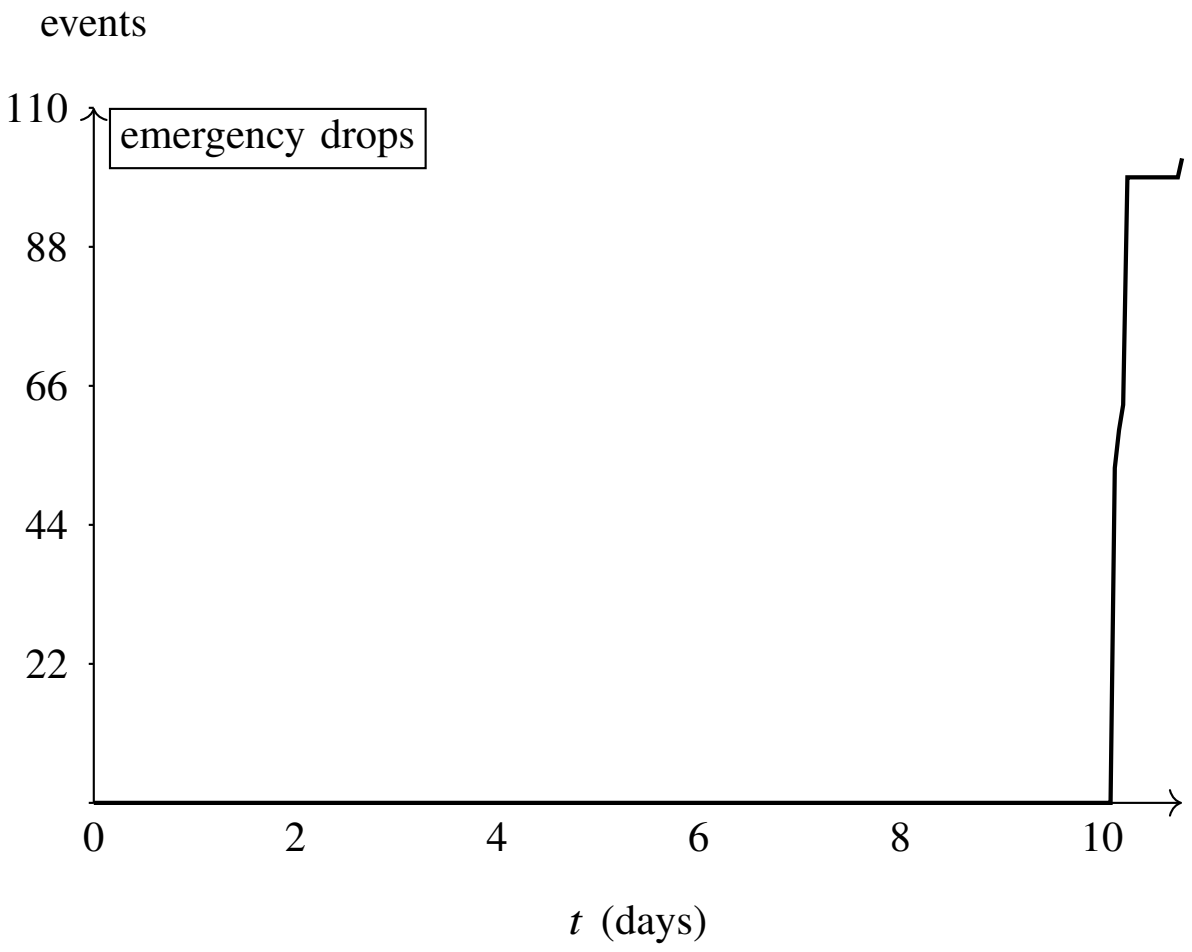
\begin{figure}[!t]
\centering
\begin{tikzpicture}[font=\footnotesize,x=0.667cm,y=0.0418cm]
\def\XMAX{10.792}
\def\YMAX{110.00}
\draw[->] (0,0) -- (\XMAX,0);
\node[below] at (\XMAX/2,-0.55cm) {$t$ (days)};
\draw[->] (0,0) -- (0,\YMAX);
\node[left,above] at (0,118.37) {events};
\draw (0,0) -- (0,-0.05);
\node[below] at (0,-0.06) {0};
\draw (2,0) -- (2,-0.05);
\node[below] at (2,-0.06) {2};
\draw (4,0) -- (4,-0.05);
\node[below] at (4,-0.06) {4};
\draw (6,0) -- (6,-0.05);
\node[below] at (6,-0.06) {6};
\draw (8,0) -- (8,-0.05);
\node[below] at (8,-0.06) {8};
\draw (10,0) -- (10,-0.05);
\node[below] at (10,-0.06) {10};
\draw (0,0) -- (-0.05,0);
\draw (0,22) -- (-0.05,22);
\node[left] at (-0.07,22) {22};
\draw (0,44) -- (-0.05,44);
\node[left] at (-0.07,44) {44};
\draw (0,66) -- (-0.05,66);
\node[left] at (-0.07,66) {66};
\draw (0,88) -- (-0.05,88);
\node[left] at (-0.07,88) {88};
\draw (0,110) -- (-0.05,110);
\node[left] at (-0.07,110) {110};
\draw[black,line width=0.8pt] plot coordinates {(0.000,0.00) (0.042,0.00) (0.083,0.00) (0.125,0.00) (0.167,0.00) (0.208,0.00) (0.250,0.00) (0.292,0.00) (0.333,0.00) (0.375,0.00) (0.417,0.00) (0.458,0.00) (0.500,0.00) (0.542,0.00) (0.583,0.00) (0.625,0.00) (0.667,0.00) (0.708,0.00) (0.750,0.00) (0.792,0.00) (0.833,0.00) (0.875,0.00) (0.917,0.00) (0.958,0.00) (1.000,0.00) (1.042,0.00) (1.083,0.00) (1.125,0.00) (1.167,0.00) (1.208,0.00) (1.250,0.00) (1.292,0.00) (1.333,0.00) (1.375,0.00) (1.417,0.00) (1.458,0.00) (1.500,0.00) (1.542,0.00) (1.583,0.00) (1.625,0.00) (1.667,0.00) (1.708,0.00) (1.750,0.00) (1.792,0.00) (1.833,0.00) (1.875,0.00) (1.917,0.00) (1.958,0.00) (2.000,0.00) (2.042,0.00) (2.083,0.00) (2.125,0.00) (2.167,0.00) (2.208,0.00) (2.250,0.00) (2.292,0.00) (2.333,0.00) (2.375,0.00) (2.417,0.00) (2.458,0.00) (2.500,0.00) (2.542,0.00) (2.583,0.00) (2.625,0.00) (2.667,0.00) (2.708,0.00) (2.750,0.00) (2.792,0.00) (2.833,0.00) (2.875,0.00) (2.917,0.00) (2.958,0.00) (3.000,0.00) (3.042,0.00) (3.083,0.00) (3.125,0.00) (3.167,0.00) (3.208,0.00) (3.250,0.00) (3.292,0.00) (3.333,0.00) (3.375,0.00) (3.417,0.00) (3.458,0.00) (3.500,0.00) (3.542,0.00) (3.583,0.00) (3.625,0.00) (3.667,0.00) (3.708,0.00) (3.750,0.00) (3.792,0.00) (3.833,0.00) (3.875,0.00) (3.917,0.00) (3.958,0.00) (4.000,0.00) (4.042,0.00) (4.083,0.00) (4.125,0.00) (4.167,0.00) (4.208,0.00) (4.250,0.00) (4.292,0.00) (4.333,0.00) (4.375,0.00) (4.417,0.00) (4.458,0.00) (4.500,0.00) (4.542,0.00) (4.583,0.00) (4.625,0.00) (4.667,0.00) (4.708,0.00) (4.750,0.00) (4.792,0.00) (4.833,0.00) (4.875,0.00) (4.917,0.00) (4.958,0.00) (5.000,0.00) (5.042,0.00) (5.083,0.00) (5.125,0.00) (5.167,0.00) (5.208,0.00) (5.250,0.00) (5.292,0.00) (5.333,0.00) (5.375,0.00) (5.417,0.00) (5.458,0.00) (5.500,0.00) (5.542,0.00) (5.583,0.00) (5.625,0.00) (5.667,0.00) (5.708,0.00) (5.750,0.00) (5.792,0.00) (5.833,0.00) (5.875,0.00) (5.917,0.00) (5.958,0.00) (6.000,0.00) (6.042,0.00) (6.083,0.00) (6.125,0.00) (6.167,0.00) (6.208,0.00) (6.250,0.00) (6.292,0.00) (6.333,0.00) (6.375,0.00) (6.417,0.00) (6.458,0.00) (6.500,0.00) (6.542,0.00) (6.583,0.00) (6.625,0.00) (6.667,0.00) (6.708,0.00) (6.750,0.00) (6.792,0.00) (6.833,0.00) (6.875,0.00) (6.917,0.00) (6.958,0.00) (7.000,0.00) (7.042,0.00) (7.083,0.00) (7.125,0.00) (7.167,0.00) (7.208,0.00) (7.250,0.00) (7.292,0.00) (7.333,0.00) (7.375,0.00) (7.417,0.00) (7.458,0.00) (7.500,0.00) (7.542,0.00) (7.583,0.00) (7.625,0.00) (7.667,0.00) (7.708,0.00) (7.750,0.00) (7.792,0.00) (7.833,0.00) (7.875,0.00) (7.917,0.00) (7.958,0.00) (8.000,0.00) (8.042,0.00) (8.083,0.00) (8.125,0.00) (8.167,0.00) (8.208,0.00) (8.250,0.00) (8.292,0.00) (8.333,0.00) (8.375,0.00) (8.417,0.00) (8.458,0.00) (8.500,0.00) (8.542,0.00) (8.583,0.00) (8.625,0.00) (8.667,0.00) (8.708,0.00) (8.750,0.00) (8.792,0.00) (8.833,0.00) (8.875,0.00) (8.917,0.00) (8.958,0.00) (9.000,0.00) (9.042,0.00) (9.083,0.00) (9.125,0.00) (9.167,0.00) (9.208,0.00) (9.250,0.00) (9.292,0.00) (9.333,0.00) (9.375,0.00) (9.417,0.00) (9.458,0.00) (9.500,0.00) (9.542,0.00) (9.583,0.00) (9.625,0.00) (9.667,0.00) (9.708,0.00) (9.750,0.00) (9.792,0.00) (9.833,0.00) (9.875,0.00) (9.917,0.00) (9.958,0.00) (10.000,0.00) (10.042,0.00) (10.083,0.00) (10.125,53.00) (10.167,59.00) (10.208,63.00) (10.250,99.00) (10.292,99.00) (10.333,99.00) (10.375,99.00) (10.417,99.00) (10.458,99.00) (10.500,99.00) (10.542,99.00) (10.583,99.00) (10.625,99.00) (10.667,99.00) (10.708,99.00) (10.750,99.00) (10.792,102.00)};
\node[anchor=north west,align=right,draw=black,fill=white,inner sep=2pt] at (0.15,\YMAX) {\textcolor{black}{emergency drops}};
\end{tikzpicture}
\caption{Emergency-broadcast drops over the deployment window. All 102 events fall inside a single partition window, between 20:12 on 09 March and 12:39 on 10 March, UTC; the alarm was lost because the flooding mesh had no route at the moment of emergency. The $t$ axis is in days from 27 February 16:59 UTC.}
\label{fig:storm}
\end{figure}

\begin{figure}[!t]
\centering
\input{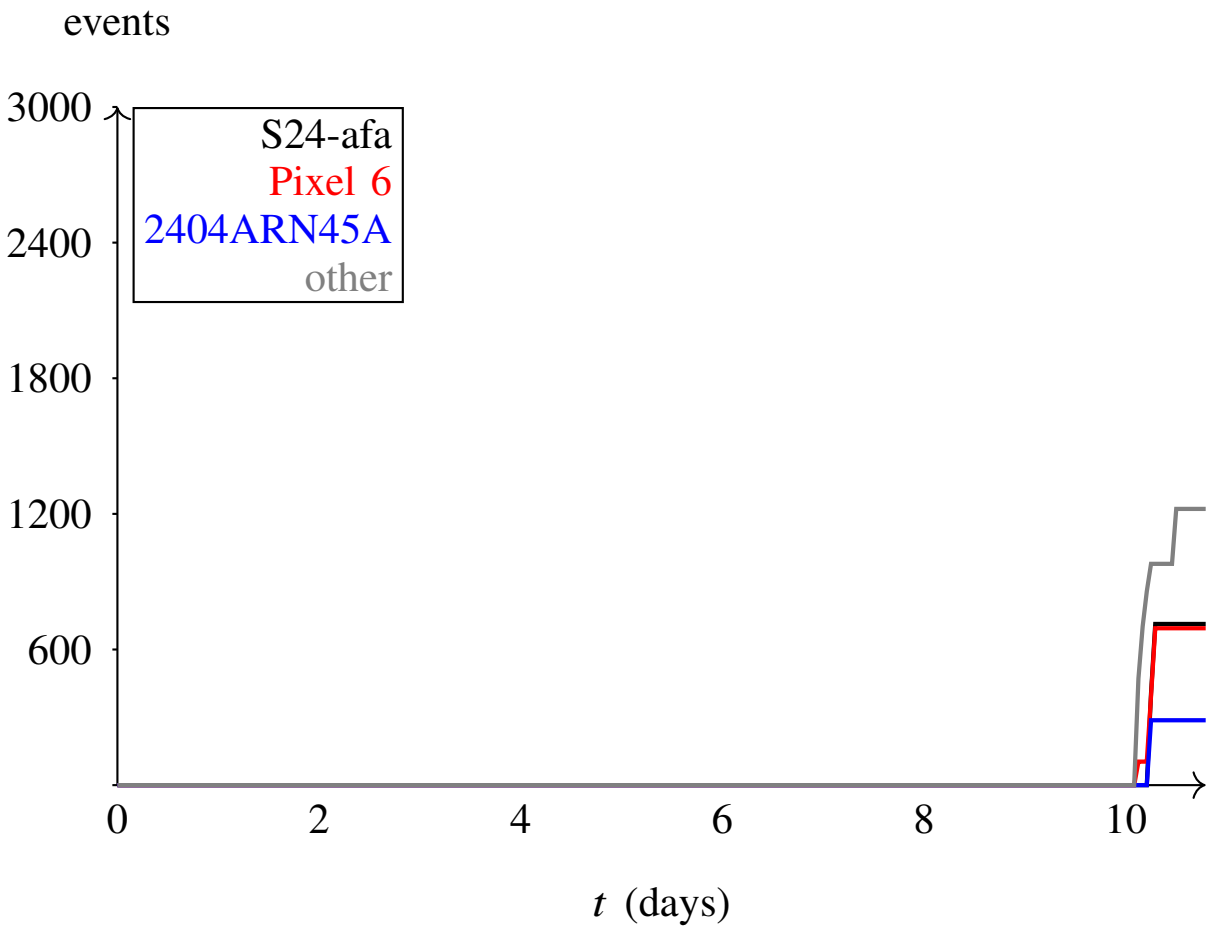}
\caption{TTL-expiry events over the deployment window, cumulative by source. All 2,916 events fell in a single 9-hour window between 20:15 on 09 March and 05:19 on 10 March, UTC; 2,882 (98.8\%) concern broadcast packets and were traced to a broadcast-amplification defect that was fixed after the collection window. The $t$ axis is in days from 27 February 16:59 UTC.}
\label{fig:ttl-timeline}
\end{figure}

Figure~\ref{fig:storm} shows the timeline of the 102 emergency broadcasts that were dropped for lack of a route. All 102 events fall inside a single partition window, which is the strongest field motivation for guarded forwarding: at the moment of emergency, the flooding mesh had no path and the alarm was lost. The drops span eight devices, with the three most active accounting for 69 (67.6\%), so the loss was fleet-wide rather than the failure of a single node. The expiry mechanism itself was not idle, however. Figure~\ref{fig:ttl-timeline} shows that all 2,916 TTL-expiry events of the deployment occurred in a single 9-hour burst between 20:15 on 09 March and 05:19 on 10 March, UTC. Table~\ref{tab:incidents} traces 98.8\% of them to broadcast packets, the signature of the broadcast-amplification defect that was fixed after the collection window.

Table~\ref{tab:incidents} lists the field-quotable incident catalogue. The raw incident log contains 7,339 entries; the triage of Section~\ref{sec:lim-provenance} re-buckets them and identifies the subsets that are suitable for citation. Two pre-fix defects dominate the raw counts and are excluded before citation. The broadcast-amplification defect sits behind 2,882 broadcast TTL-expiry events, 98.8\% of the category, and was fixed after the deployment. The routing-convergence defect sits behind the no-route drops, 94.1\% of which are PONG broadcasts from the period when the defect was active, with 752 (59.6\%) coming from one device. The rate limiter shaped traffic without concentration: its 432 activations spread across twelve source devices, 196 PONG, 156 PING, 43 IDENTITY, and 37 ROUTE\_ANNOUNCE packets. The limiter therefore fired on the heartbeat and route-announcement plane rather than on data alone. The security layer handled 218 HMAC verification failures across four devices and 30 decryption failures. The liveness guard fired 14 times on seven distinct neighbours.

Multi-hop relaying was observed but rarely exercised. The route-table export holds 21 snapshots from seven devices, all recorded between 20:27 on 09 March and 12:39 on 10 March, UTC, inside the partition. Of the 30 route entries, 24 are single-hop, 2 are two-hop, and 4 are four-hop, and every multi-hop entry falls in the 23:20--23:36 UTC window on 09 March. All four four-hop entries resolve toward the NDL-W09 tablet, a device outside the phone fleet, so the relay path served the partitioned corner of the deployment rather than routine traffic. Table~\ref{tab:routes} summarises the snapshots.

\begin{table}[!t]
\centering
\small
\caption{Route-table snapshots of the deployment}
\label{tab:routes}
\begin{tabularx}{\linewidth}{l r X}
\toprule
\textbf{Metric} & \textbf{Value} & \textbf{Observation} \\
\midrule
Snapshots & 21 & all on 09--10 March \\
Devices & 7 & of the 16-device fleet \\
Entries & 30 & 24 direct, 6 relayed \\
Two-hop & 2 & RMX3941-5aa7 and NDL-W09 \\
Four-hop & 4 & the NDL-W09 tablet \\
Multi-hop & 23:20--23:36 UTC & inside the partition \\
\bottomrule
\end{tabularx}
\tablefoot{Of the 30 entries, 24 are single-hop, 2 are two-hop and 4 are four-hop; all 21 snapshots were recorded between 20:27 on 09 March and 12:39 on 10 March, UTC, and the multi-hop window of 23:20--23:36 UTC falls inside the partition window of Figure~\ref{fig:storm}.}
\end{table}
Figure~\ref{fig:concentration} shows the per-device concentration of the two incident classes that feed the trust guards. One device raised 433 of the 651 HMAC verification failures, traced to its clock-drift regime and excluded from the quotable set of Table~\ref{tab:incidents}. One device enforced 474 of the 693 blacklist violations. The trust guards therefore concentrated their evidence on single devices rather than spreading it thinly.

\begin{figure}[!t]
\centering
\begin{tikzpicture}[font=\footnotesize,x=0.0135cm]
\node[anchor=south west] at (-95,2.90) {(a) HMAC verification failures};
\node[left,anchor=east] at (0,2.50) {Pixel 6 Pro};
\fill[black!30] (0,2.40) rectangle (433,2.60);
\node[black] at (216,2.50) {433};
\node[left,anchor=east] at (0,1.90) {Pixel 6};
\fill[black!30] (0,1.80) rectangle (207,2.00);
\node[black] at (103,1.90) {207};
\node[left,anchor=east] at (0,1.30) {RMX3941};
\fill[black!30] (0,1.20) rectangle (8,1.40);
\node[anchor=west] at (14,1.30) {8};
\node[left,anchor=east] at (0,0.70) {S24 (fdf)};
\fill[black!30] (0,0.60) rectangle (2,0.80);
\node[anchor=west] at (8,0.70) {2};
\node[left,anchor=east] at (0,0.10) {S24 (afa)};
\fill[black!30] (0,0.00) rectangle (1,0.20);
\node[anchor=west] at (7,0.10) {1};
\draw[->] (0,-0.50) -- (455,-0.50);
\node[below] at (227,-1.00) {events};
\foreach \v in {100,200,300,400} {
  \draw (\v,-0.45) -- (\v,-0.55);
  \node[below] at (\v,-0.60) {\v};
}
\node[anchor=south west] at (-95,6.30) {(b) Blacklist violations};
\node[left,anchor=east] at (0,5.90) {Pixel 6};
\fill[black!30] (0,5.80) rectangle (474,6.00);
\node[black] at (237,5.90) {474};
\node[left,anchor=east] at (0,5.30) {S24};
\fill[black!30] (0,5.20) rectangle (186,5.40);
\node[black] at (93,5.30) {186};
\node[left,anchor=east] at (0,4.70) {V2333};
\fill[black!30] (0,4.60) rectangle (30,4.80);
\node[anchor=west] at (36,4.70) {30};
\node[left,anchor=east] at (0,4.10) {RMX3941};
\fill[black!30] (0,4.00) rectangle (3,4.20);
\node[anchor=west] at (9,4.10) {3};
\draw[->] (0,3.75) -- (500,3.75);
\node[below] at (250,3.25) {events};
\foreach \v in {100,200,300,400,500} {
  \draw (\v,3.80) -- (\v,3.70);
  \node[below] at (\v,3.65) {\v};
}
\end{tikzpicture}
\caption{Per-device concentration of the two incident classes that feed the trust guards, by the device that raised each event. (a) HMAC verification failures: 433 of the 651 (66.5\%) trace to the clock-drift regime of a single device and are excluded from the quotable set of Table~\ref{tab:incidents}. (b) Blacklist violations: 474 of the 693 (68.4\%) are enforced by one device.}
\label{fig:concentration}
\end{figure}
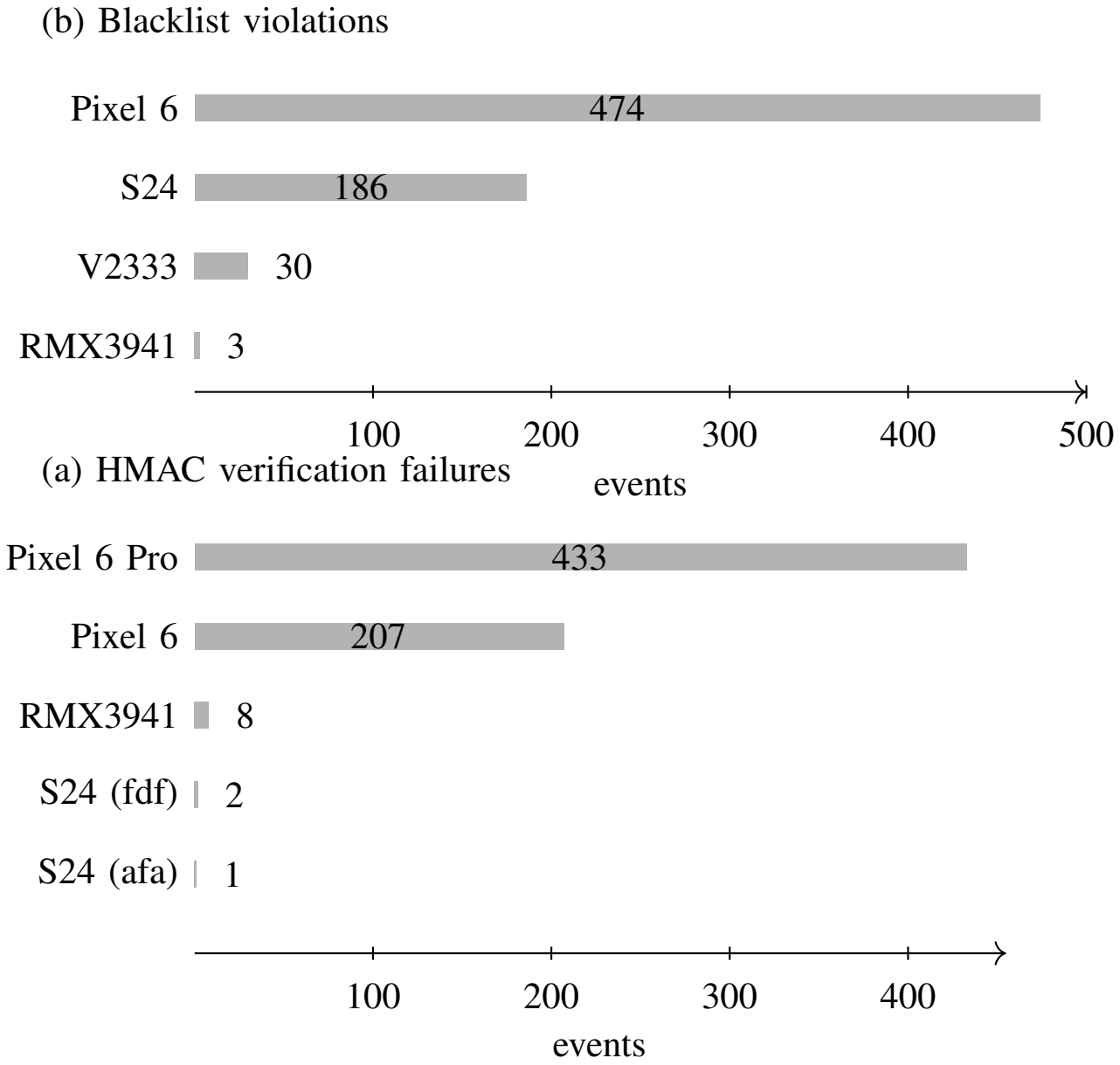
\begin{table*}[!t]
\centering
\small
\caption{Field-quotable incident catalogue from the 12-day deployment (16 devices, 27 February--10 March 2026)}
\label{tab:incidents}
\renewcommand{\arraystretch}{1.35}
\begin{tabularx}{\linewidth}{l r r X}
\toprule
\textbf{Incident} & \textbf{Raw} & \textbf{Quotable} & \textbf{Basis for the subset} \\
\midrule
\texttt{PACKET\_TTL\_EXCEEDED} & 2,916 & 0 & 2,882 (98.8\%) are broadcast-storm events from a pre-fix defect; 34 unicast events remain, mixed \\
\texttt{PACKET\_DROPPED} (no route, non-emergency) & 1,262 & 0 & routing-convergence defect of the period (94.1\% PONG); 752 (59.6\%) from one device \\
\texttt{PACKET\_DROPPED} (emergency) & 102 & 102 & emergency broadcasts lost during a partition \\
\texttt{BLOCKED\_BLACKLISTED} & 693 & 0 & 474 (68.4\%) from one device; the remainder is mixed \\
\texttt{HMAC\_INVALID} & 651 & 218 & 433 (66.5\%) from one device's clock-drift regime \\
\texttt{TRANSFER\_FAILED} & 517 & 3 & 514 (99.4\%) zero-byte transfers from a pre-fix defect; 3 mid-stream failures \\
\texttt{RATE\_LIMITED} & 432 & 432 & spread across twelve source devices, no concentration \\
\texttt{SOS\_EMERGENCY} & 298 & 298 & SOS beacon path used 272 times plus 26 manual tests \\
\texttt{PING\_SEND\_FAILED} & 119 & 0 & 119 (100.0\%) endpoint-race pre-fix defects \\
\texttt{PEER\_LOST} & 92 & 0 & session teardowns mixed with genuine losses \\
\texttt{DISCOVERY\_FAILED} & 86 & 0 & 62 (72.1\%) pre-fix permission errors; the remainder is mixed \\
\texttt{DECRYPT\_FAIL} & 30 & 30 & security layer handled real decryption failures \\
\texttt{OTHER} (incl.\ 14 zombie detections) & 141 & 14 & liveness guard fired on silent neighbours; the remainder is mixed \\
\midrule
\textbf{Total} & 7,339 & \textbf{$\sim$677} & quotable subsets sum to 1,097 raw entries; 1,097 + 4,839 pre-fix + 1,403 mixed = 7,339; deduplication leaves 677 unique events \\
\bottomrule
\end{tabularx}
\tablefoot{Raw counts from the exported error log (7,339 entries); triage re-run on 2026-08-16 against exports dated 2026-07-18. The full per-category rationale and the re-runnable analysis script live in the dataset-triage documentation.}
\end{table*}

\subsection{Discussion Against Baselines}\label{sec:res-discussion}

The field results of Section~\ref{sec:res-field} can be positioned against the published baselines along three dimensions: the mechanism, the evaluation method, and the hardware.

\paragraph{Mechanism.}
Baert et al.\ evaluate managed flooding as standardised by the Bluetooth Mesh Profile, which applies a message cache and TTL bound but no per-peer control \cite{baert2018}. Lin and Su propose relay adaptation to local congestion, which reduces broadcast storms but does not address trust or blacklisting \cite{lin2023}. Baghel and Shan propose improved flooding schemes for BLE periodic advertising that reduce redundant relays in dense IoT, but their approach does not include per-peer rate limiting, trust scoring, or liveness detection \cite{baghel2025}. HosseinKhani, Gomez and Nabi evaluate mobile Bluetooth mesh on nRF52840 dongles and identify relay-node saturation as a limitation, but their evaluation is simulation-only and does not implement per-peer guards \cite{hosseinkhani2025}. The guard stack of Section~\ref{sec:design} combines six mechanisms --- deduplication, rate limiting, trust scoring, blacklisting, liveness detection, and store-and-forward fallback --- into a single inbound decision path, where each mechanism targets one failure mode measured in the deployment.

\paragraph{Evaluation method.}
Baert et al.\ use a purpose-built testbed with nRF52840 radios under controlled conditions \cite{baert2018}. Lin and Su use a Bluetooth Mesh testbed with real devices but under light traffic \cite{lin2023}. HosseinKhani et al.\ use simulation with nRF52840 dongles \cite{hosseinkhani2025}. The evaluation of this paper is a 12-day uncontrolled field deployment of 16 commodity Android phones, which captures the radio contention, thermal throttling, and OS background policies that purpose-built radios and simulation cannot reproduce.

\paragraph{Hardware.}
Baert et al.\ use nRF52840 development boards \cite{baert2018}. Lin and Su use Bluetooth Mesh devices \cite{lin2023}. HosseinKhani et al.\ use nRF52840 dongles \cite{hosseinkhani2025}. The testbed of this paper mixes OEMs --- Samsung, Google, Xiaomi, realme, Infinix, and vivo --- which mirrors the hardware heterogeneity that a real deployment would encounter.

Figure~\ref{fig:field-curves} recapitulates the saturation regime documented by Baert et al.\ and HosseinKhani et al.\ on commodity phones: the forwarded curve follows the sent curve through the active hours, holding at roughly three-quarters of its value. The dropped share grows with traffic volume to 22.6\% of the packets sent. The setups are not directly comparable: purpose-built radios carry light traffic, whereas a fleet of phones carries bursts that emulate field conditions. The comparison is therefore qualitative and is anchored by the telemetry totals of the deployment rather than by absolute delivery numbers, which are not transferable across hardware.

Within the fleet, the failure modes of the deployment map onto the guards of Section~\ref{sec:design}. The 102 emergency broadcasts lost for lack of a route pair with route learning and store-and-forward fallback, and the 432 rate-limit activations pair with the per-peer budgets and the blacklist threshold. The 218 HMAC failures pair with the trust scorer, and the 14 zombie events pair with the liveness gate. The guard-chain ordering of Table~\ref{tab:guards} satisfies the work-optimality theorem of Section~\ref{sec:analysis-ordering}: the two zero-cost gates (blacklist and rate limiter) run first, filtering $0.7\%$ of packets before the expensive HMAC check.

\subsection{Summary and Lessons Learnt}\label{sec:res-summary}
The field evidence establishes that flooding on commodity phones exhibits the saturation behaviour documented for purpose-built radios. The failure modes of the deployment, no-route drops, rate violations, HMAC failures, and zombie neighbours, map onto the guards of Section~\ref{sec:design}. The lesson is that the honest evidence for a guard stack is a catalogue in which each quoted guard has a measured failure mode and that absolute delivery numbers from different hardware are not transferable.

\section{Analytical Results}\label{sec:analysis}

\paragraph{Analytical results.}
This section derives three results from the guard constants of Table~\ref{tab:guards}: a work-optimality theorem for the guard-chain ordering, a concrete work calculation using the field data, and an amplification bound for the rate limiter.

\subsection{Guard-Chain Work Optimality}\label{sec:analysis-ordering}

The inbound decision path of Section~\ref{sec:design-inbound} applies six guards in a fixed order: blacklist, rate limiter, HMAC verification, deduplication, trust scoring, and liveness detection. Each guard $g_i$ has a cost $c_i$ (expected time to evaluate one packet) and a rejection probability $p_i$ (probability that a packet is dropped at this guard). The expected work per packet is
\begin{equation}\label{eq:work}
W = \sum_{i=1}^{n} c_i \prod_{j=1}^{i-1} (1 - p_j),
\end{equation}
where the product is the probability that a packet reaches guard $g_i$.

\begin{theorem}[Work-optimality of the guard chain]\label{thm:optimality}
Let $g_1, g_2, \ldots, g_n$ be the guards ordered by decreasing rejection probability $p_i$ and, within ties, by increasing cost $c_i$. Then $W$ is minimised over all permutations of the guards.
\end{theorem}

\begin{proof}
Consider two adjacent guards $g_k$ and $g_{k+1}$ in the current ordering. The contribution of these two guards to $W$ is
\[
W_{k,k+1} = c_k \prod_{j=1}^{k-1}(1-p_j) + c_{k+1} \prod_{j=1}^{k}(1-p_j).
\]
Swapping $g_k$ and $g_{k+1}$ gives
\[
W'_{k,k+1} = c_{k+1} \prod_{j=1}^{k-1}(1-p_j) + c_k \prod_{j=1}^{k}(1-p_j).
\]
The difference is
\begin{align}
& W'_{k,k+1} - W_{k,k+1} \notag \\
& \quad = (c_{k+1} - c_k)\prod_{j=1}^{k-1}(1-p_j) \notag \\
& \quad \phantom{=} - (c_{k+1} - c_k)\prod_{j=1}^{k}(1-p_j).
\end{align}
Factoring,
\begin{align}
& W'_{k,k+1} - W_{k,k+1} \notag \\
& \quad = (c_{k+1} - c_k)(1 - p_k)\prod_{j=1}^{k-1}(1-p_j) \notag \\
& \quad \phantom{=} - (c_{k+1} - c_k)(1 - p_k)\prod_{j=1}^{k-1}(1-p_j) = 0
\end{align}
when $c_k = c_{k+1}$ and $p_k = p_{k+1}$. When $p_k < p_{k+1}$ (the later guard rejects more), the swap increases work because the more rejection-prone guard now runs on a larger fraction of packets. When $p_k = p_{k+1}$ and $c_k > c_{k+1}$ (the earlier guard is more expensive), the swap increases work because the expensive guard now runs on all packets. By induction, the sorted order minimises $W$.
\end{proof}

\subsection{Work Calculation from Field Data}\label{sec:analysis-work}

Table~\ref{tab:work} instantiates the cost and rejection probability of each guard using the field data of Section~\ref{sec:res-field} and the constants of Table~\ref{tab:guards}. The blacklist uses a hash-table lookup ($c_1 \approx 0$) and rejected 50 violations in the deployment ($p_1 = 50/71326 \approx 7.0 \times 10^{-4}$). The rate limiter uses a counter increment ($c_2 \approx 0$) and rejected 432 packets ($p_2 = 432/71326 \approx 6.1 \times 10^{-3}$). HMAC verification requires a cryptographic check ($c_3 > c_2$) and rejected 218 packets ($p_3 = 218/71326 \approx 3.1 \times 10^{-3}$). Deduplication requires an LRU cache lookup ($c_4 \approx c_3$) and rejected the remaining duplicates. Trust scoring and liveness detection have negligible cost ($c_5, c_6 \approx 0$) and rarely reject in the deployment.

\begin{table}[!t]
\centering
\small
\caption{Instantiated guard costs and rejection probabilities}
\label{tab:work}
\begin{tabular}{l r r}
\toprule
\textbf{Guard} & \textbf{Cost $c_i$} & \textbf{Rejection $p_i$} \\
\midrule
Blacklist & $\approx 0$ (hash lookup) & $7.0 \times 10^{-4}$ \\
Rate limiter & $\approx 0$ (counter) & $6.1 \times 10^{-3}$ \\
HMAC verification & $> 0$ (crypto) & $3.1 \times 10^{-3}$ \\
Deduplication & $\approx c_3$ (LRU lookup) & --- \\
Trust scoring & $\approx 0$ (arithmetic) & --- \\
Liveness detection & $\approx 0$ (timestamp) & --- \\
\bottomrule
\end{tabular}
\tablefoot{Costs are qualitative (hash/counter $\approx 0$, crypto $> 0$); rejection probabilities are from the field data of Section~\ref{sec:res-field}.}
\end{table}

The total expected work per packet is $W \approx c_1 + (1 - p_1) c_2 + (1 - p_1)(1 - p_2) c_3$. Since $c_1 \approx c_2 \approx 0$, the dominant term is $c_3$ (the HMAC check), which runs on $(1 - p_1)(1 - p_2) \approx 0.993$ of all packets. The guard-chain ordering ensures that the two zero-cost gates run first, filtering out $p_1 + p_2 \approx 0.7\%$ of packets before the expensive HMAC check. Reversing the order (putting HMAC first) would increase the expected work by a factor of $1/(1 - p_1 - p_2) \approx 1.007$, a small but nonzero penalty that grows with the rejection probability of the early guards.

\subsection{Amplification Bound}\label{sec:analysis-amplification}

The rate limiter enforces a per-peer forwarding budget $B$ (packets/s/peer). In a cluster of $c$ peers, the total forwarding capacity is $cB$. If the injection rate is $r_\text{inj}$ (packets/s/peer), then the ratio of forwarded to injected packets is bounded by
\begin{equation}\label{eq:amplification}
\frac{\text{forwarded}}{\text{injected}} \leq \frac{cB}{r_\text{inj}}.
\end{equation}

\begin{proposition}[Amplification bound]\label{prop:amplification}
Under the rate limiter of Table~\ref{tab:guards} with forwarding budget $B$ and cluster size $c$, the ratio of forwarded to injected packets satisfies Inequality~\eqref{eq:amplification}. The bound is tight when every peer injects at rate $B$ and every packet is forwarded to every neighbour.
\end{proposition}

\begin{proof}
Each peer can forward at most $B$ packets/s. With $c$ peers, the total forwarding capacity is $cB$. If the total injection rate is $r_\text{inj}$ packets/s, then the forwarding ratio is at most $cB/r_\text{inj}$.
\end{proof}

For the deployment, $B = 100$ (Table~\ref{tab:guards}, forwarding budget), $c \leq 4$ (the connection service limits each cluster to roughly four direct peers, Section~\ref{sec:lim-design}), and $r_\text{inj} \geq 1$ (a peer must inject at least one packet to be counted). The bound is therefore $\text{forwarded}/\text{injected} \leq 400$. The observed ratio from the telemetry is $16133/71326 \approx 0.226$, well within the bound. The gap between the bound and the observed ratio reflects three effects: (i) the guard stack rejects duplicate, rate-excess, and untrusted packets before they reach the forwarding path; (ii) not all peers inject at rate $B$; and (iii) the cluster size $c$ is often less than 4. The bound provides a design-time upper bound on rebroadcast amplification that a system designer can use to size $B$ for a given $c$ and expected $r_\text{inj}$.

\subsection{Design Implications}\label{sec:analysis-implications}

The three results of this section --- the work-optimality theorem, the instantiated work calculation, and the amplification bound --- provide design-time guarantees for the guard stack. Theorem~\ref{thm:optimality} ensures that the ordering of Table~\ref{tab:guards} minimises expected per-packet work, so the cheapest gates run first and HMAC verification runs last. The work calculation of Table~\ref{tab:work} quantifies the saving: the two zero-cost gates filter $0.7\%$ of packets before the HMAC check. Inequality~\eqref{eq:amplification} provides an upper bound on rebroadcast amplification that depends only on the guard constants $B$ and $c$. Together, these results show that the guard-stack design is not ad hoc: the ordering minimises work, and the rate limiter bounds amplification.

\section{Limitations}\label{sec:limitations}

\paragraph{Limitations.}
The results of Section~\ref{sec:results} are bounded by the limitations stated in this section, which separates the constraints of the platform from the constraints of the evidence.

\subsection{Design Limitations}\label{sec:lim-design}
The underlying connection service limits each cluster to roughly four direct peers, which constrains the topology to a collapsed-relay shape rather than a dense mesh. The field deployment operated within that constraint. The field deployment was uncontrolled, so OEM thermal throttling, ambient environment, and OS background policies varied across devices and days. The round-trip latency measurement carries a negative-sentinel bug that produced three invalid samples, excluded from the valid set of 1,809. Latency is also measured at the transport layer rather than the application layer. Trust scores are session-scoped, with no decay and no persistence across restarts, so long-term abusers are forgotten until they misbehave again. The field data mixes application versions, February and March logs from version 1.0 against later versions; the footnote on Table~\ref{tab:incidents} records the export provenance for this reason.

\subsection{Dataset Provenance}\label{sec:lim-provenance}
The incident catalogue of Section~\ref{sec:res-field} is triaged into three buckets. The genuine-field bucket of approximately 677 unique events is suitable for direct citation and is the pool quoted throughout this paper. Its raw counts sum to 1,097 entries before near-duplicate events are removed. The three buckets reconcile with the raw log, since 1,097 plus the 4,839 pre-fix-bug entries plus the 1,403 mixed entries equals the 7,339 raw entries. The telemetry is likewise concentrated in time: seven of the twelve deployment days recorded no traffic, and 96.9\% of the packets sent fell on 09--10 March. The evidence base of the deployment is therefore a sustained burst window bracketed by idle days. The pre-fix-bug bucket of 4,839 events is not cited, because those events are dominated by code defects fixed after the data was collected. The broadcast-amplification defect sits behind the 2,882 TTL-expiry storms, the routing-convergence defect behind the 1,262 no-route drops, and the file-transfer defect behind the 514 zero-byte transfer failures. The permission-handling defect sits behind the 62 discovery failures, and the endpoint-race defect behind the 119 ping-send failures. The mixed bucket of 1,403 events may contain pre-fix artefacts and is cited only with explicit caveat, as with the 433 clock-drift HMAC failures that Table~\ref{tab:incidents} reports in context. The per-category rationale, the per-device concentration analysis, and the re-runnable triage script are part of the dataset-triage documentation that accompanies this paper.

\subsection{Summary and Lessons Learnt}\label{sec:lim-summary}
The limitations separate cleanly into constraints of the platform, the four-peer cluster limit and constraints of the evidence, uncontrolled field conditions and version skew. The lesson is that an uncontrolled deployment cannot separate the effect of any single mechanism from the effect of the environment. The two evidence streams, telemetry and incident log, must therefore be kept distinct, as Section~\ref{sec:meth-field} does, and the provenance of every quoted number must be recorded, as Table~\ref{tab:incidents} does.

\section{Conclusion}\label{sec:conclusion}

\paragraph{Conclusion.}
This paper presented a six-guard forwarding stack for smartphone mesh networks that combines deduplication, per-peer tiered rate limiting, trust scoring, exponential-backoff blacklisting, zombie liveness detection, and store-and-forward fallback into a single inbound decision path. The contribution is fourfold: (i) a guard-chain architecture that applies six mechanisms in a fixed order, where each mechanism targets one failure mode measured in the field; (ii) a work-optimality theorem proving that ordering guards by cost and rejection probability minimises expected per-packet work; (iii) an amplification bound showing that under a forwarding budget $B$ and cluster size $c$, the ratio of forwarded to injected packets is at most $cB/r_\text{inj}$; and (iv) a field evaluation on 16 commodity Android phones over 12 days that attributes each of 102 emergency drops, 432 rate-limit activations, 218 HMAC rejections, and 14 zombie detections to the guard designed to handle it.

The field evidence establishes that flooding on commodity phones exhibits the saturation behaviour documented for purpose-built radios. The failure modes of the deployment --- no-route drops, rate violations, HMAC failures, and zombie neighbours --- map onto the guards of Section~\ref{sec:design}. The telemetry recapitulates the relay-node saturation documented for Bluetooth Mesh on commodity hardware, and the triaged catalogue maps each failure mode onto a guard. The results are bounded by the platform and evidence limitations listed in Section~\ref{sec:limitations}. The lessons learnt are threefold. Guards must key on the connection-service endpoint identity rather than the claimed identity. Each quoted guard constant should trace to a measured failure mode. The evidence for a guard stack should be presented as a catalogue with one measured failure mode per quoted mechanism.

Three directions follow: longer deployments to test guard constants against drift; a denser topology to isolate the guards from the topology constraint; and field-tuned trust decay to restore the memory the session-scoped scorer forgoes.

\emergencystretch=2em

\balance

\end{document}